\documentclass[aps,prb,a4paper,10pt,twocolumn,showpacs,floatfix,superscriptaddress,preprintnumbers,longbibliography]{revtex4-2}
\makeatletter

\newcommand{\Rmnum}[1]{\expandafter\@slowromancap\romannumeral #1@}
\makeatother
\usepackage{float}
\usepackage{indentfirst}
\usepackage{dcolumn,graphicx,color,booktabs,microtype,afterpage}

\usepackage{amssymb}
\usepackage{amsmath}
\usepackage[charter,greekuppercase=italicized]{mathdesign}
\usepackage{sidecap}
\usepackage[pagewise]{lineno}
\usepackage{bm}
\graphicspath{{./}{figure/}}
\renewcommand{\tablename}{Table}
\makeatletter\renewcommand{\fnum@figure}[1]{\figurename~\thefigure.~}\makeatother
\makeatletter\renewcommand{\fnum@table}[1]{\tablename~\thetable.}\makeatother

\newcount\hh \newcount\mm
\hh=\time \divide\hh by 60
\mm=\hh \multiply\mm by 60 \mm=-\mm
\advance\mm by \time
\def\now{\number\hh:\ifnum\mm<10{}0\fi\number\mm}

\usepackage[colorlinks,plainpages=false,linkcolor=blue,urlcolor=blue,citecolor=blue,pdfpagemode=UseNone,pdfstartview=FitBH]{hyperref}

\begin{document}

	\makeatletter\renewcommand{\ps@plain}{%
		\def\@evenhead{\hfill\itshape\rightmark}%
		\def\@oddhead{\itshape\leftmark\hfill}%
		\renewcommand{\@evenfoot}{\hfill\small{--~\thepage~--}\hfill}%
		\renewcommand{\@oddfoot}{\hfill\small{--~\thepage~--}\hfill}%
	}\makeatother\pagestyle{plain}


\preprint{\textit{Preprint: \today, \now}}

\title{Coexistence of long- and short-range orders in the spin-$\frac{5}{2}$ triangular-lattice antiferromagnet Ba$_3$MnTa$_2$O$_9$}

\author{Bocheng\ Yu}
\affiliation{School of Physics, East China Normal University, Shanghai 200241, China}
\author{Otkur\ Omar}
\affiliation{Department of Physics, University of Science and Technology of China, Hefei, 230026 Anhui, China}

\author{Jing\ Meng}
\affiliation{School of Physics, East China Normal University, Shanghai 200241, China}
\author{Yanran\ Yang}
\affiliation{School of Physics, East China Normal University, Shanghai 200241, China}
\author{Zengyao\ Wang}
\affiliation{School of Physics, East China Normal University, Shanghai 200241, China}
\author{Zhenmeng\ Jiang}
\affiliation{Department of Physics, University of Science and Technology of China, Hefei, 230026 Anhui, China}
\author{Lunhua\ He}
\affiliation{Beijing National Laboratory for Condensed Matter Physics and Institute of Physics, Chinese Academy of Sciences, Beijing, 100190, China}
\affiliation{Spallation Neutron Source Science Center, Dongguan, 523803, China}

\author{Huaile\ Lu}
\affiliation{Spallation Neutron Source Science Center, Dongguan, 523803, China}
\author{Wu\ Xie}
\affiliation{Spallation Neutron Source Science Center, Dongguan, 523803, China}

\author{Yang\ Xu}
\affiliation{School of Physics, East China Normal University, Shanghai 200241, China}
\affiliation{Key Laboratory of Polar Materials and Devices (MOE), East China Normal University, Shanghai 200241, China}

\author{Qingfeng\ Zhan}
\affiliation{School of Physics, East China Normal University, Shanghai 200241, China}
\affiliation{Key Laboratory of Polar Materials and Devices (MOE), East China Normal University, Shanghai 200241, China}
\author{Jie\ Ma}
\affiliation{Key Laboratory of Artificial Structures and Quantum Control, Shenyang National Laboratory for Materials Science,\\ School of Physics and Astronomy, Shanghai Jiao Tong University, Shanghai 200240, China}
\author{Shang\ Gao}\email[Corresponding author:\\]{sgao@ustc.edu.cn}
\affiliation{Department of Physics, University of Science and Technology of China, Hefei, 230026 Anhui, China}

\author{Toni\ Shiroka} \email[Corresponding authors:\\]{tshiroka@phys.ethz.ch}
\affiliation{Center for Neutron and Muon Sciences, Paul Scherrer Institut, CH-5232 Villigen PSI, Switzerland}
\affiliation{Laboratorium f\"ur Festk\"orperphysik, ETH-H\"onggerberg, CH-8093 Z\"urich, Switzerland}
\author{Tian\ Shang}\email[Corresponding authors:\\]{tshang@phy.ecnu.edu.cn}
\affiliation{School of Physics, East China Normal University, Shanghai 200241, China}
\affiliation{Key Laboratory of Polar Materials and Devices (MOE), East China Normal University, Shanghai 200241, China}

\begin{abstract}
Spin fluctuations, driven by low-dimensional magnetism and magnetic frustration, play a crucial role in many exotic quantum magnets.
Here, we report on the systematic study of the spin-5/2 Ba$_3$MnTa$_2$O$_9$ (BMTO) triple-perovskite compound primarily using neutron scattering and muon-spin
spectroscopy ({\textmu}SR) techniques.
In BMTO, magnetic Mn$^{2+}$ ions form a quasi-two-dimensional triangular sublattice and undergo a magnetic transition at $T_\mathrm{N}$ $\approx$ 3\,K, below which the moments on both nonequivalent sites form a 120$^\circ$ AFM order within the $ab$-plane and are antiferromagnetically aligned along the $c$-axis. Despite exhibiting a long-range AFM order, in the magnetically ordered state of BMTO, the zero-field {\textmu}SR spectra reveal persistent spin fluctuations that are significantly larger than those of most frustrated magnets with different magnetic lattices. The neutron diffraction results suggest a sizable anti-site mixing between Mn and Ta atoms in BMTO and the coexistence of long- and short-range magnetic orders, which might account for the enhanced spin fluctuations and the absence of coherent oscillation in the {\textmu}SR spectra. Such anti-site mixing can also occur in other triple-perovskite families of materials. Our work highlights an interesting frustrated magnetic system that can be used to explore exotic states, but it also calls for a re-examination of the effect of disorder on the magnetic properties of other triple perovskites.
\end{abstract}

\maketitle\enlargethispage{3pt}

\vspace{-5pt}
\section{\label{sec:Introduction}Introduction}\enlargethispage{8pt}

In magnetic lattices such as triangular, kagome, and honeycomb structures, geometrical constraints give rise to geometric frustration, a central theme in condensed matter physics that underlies a wealth of novel phenomena.
Research on frustrated magnets centers predominantly on magnetic frustration, which is frequently observed in magnetic materials with peculiar sublattices, such as kagome, honeycomb, and triangular~\cite{paddison2017,li2020,cheng2011,zhou2012,gao2022,sheng2025,bordelon2019,xiang2024,ding2018,fak2012,helton2007,singh2012,matsumoto2024,zhong2020,lefrancois2016,sears2015}.
Due to the relatively small energy scales, in frustrated systems spin fluctuations facilitate the emergence of numerous exotic magnetic states, such as spin ice~\cite{skjaervo2020,gingras2014}, quantum spin liquids (QSL)~\cite{balents2010,broholm2020,zhou2017,savary2017}, spin supersolids~\cite{heidarian2005,yamamoto2014,sellmann2015}, Bose-Einstein condensation~\cite{matsubara1956,giamarchi2008,zapf2014}, etc.
The two-dimensional or quasi-two dimensional triangular-lattice antiferromagnets are among the best models for investigating the low-dimensional magnetism and the occurrence of above phenomena~\cite{paddison2017,li2020,cheng2011,zhou2012,gao2022,sheng2025,bordelon2019,xiang2024}.

The quasi-two-dimensional triangular-lattice magnets $A_3BC_2$O$_9$ ($A$ = Ba, Sr; $B$ = Co, Ni, Mn, Cu; $C$ = Sb, Nb, Ta) with triple-perovskite crystal structure
exhibit rich magnetic properties and represent one of the ideal platforms for investigating novel quantum phenomena~\cite{lal2023,lee2017,yokota2014,ranjith2017,jiao2022,xu2007,zhou2012,lee2014,shu2023,tian2014,hwang2012,cheng2011,ma2016,fak2017,hossain2024,bhattacharya2024,zhou_2_2011,kundu2020,takubo2021,nakatsuji2012}. Their crystal structures and magnetic properties are summarized in Figs.~S1-S2 and Table~S1 of the Supplementary Materials~\cite{Supple}, and Refs.~\onlinecite{doi2004,primo2001,battle2015,lee2016-3,liu2016,Paddison2013} therein.
Most of the Sb-based compounds crystallize in a space group $P6_3$/$mmc$ (No.~194) or $P6_3mc$ (No.~186). Ba$_3$CoSb$_2$O$_9$ exhibits a 120$^\circ$ antiferromagnetic (AFM) order, a field-induced up-up-down (UUD) phase , and QSL characteristics evidenced by broad gapless and nondispersive continua in the excitation spectra~\cite{zhou2012,ma2016}. In Ba$_3$NiSb$_2$O$_9$, the lattice distortion caused by chemical or physical pressure enhances the magnetic frustration which, in turn, suppresses magnetic order and stabilizes a possible QSL state~\cite{cheng2011,fak2017}.  Ba$_3$MnSb$_2$O$_9$ becomes antiferromagnetically ordered at a temperature below $T_\mathrm{N}$ = 7\,K~\cite{jiao2022,lee2014,shu2023}. The inelastic neutron scattering reveals a quasi-two-dimensional triangular-lattice AFM Heisenberg model with nearly isotropic interactions in Ba$_3$MnSb$_2$O$_9$, where the interlayer interaction is almost negligible compared with the intralayer interactions~\cite{shu2023}.

Unlike the Sb-based compounds, the Nb and Ta analogues crystallize in the $P\bar{3}m1$ (No.~164) space group, which exhibits much weaker interlayer exchange interactions. Frustrated interactions and magnetic anisotropy play a key role in determining the magnetic phase diagram of Ba$B$Nb$_2$O$_9$~\cite{jiao2022}. Two successive magnetic transitions, including collinear and 120$^\circ$ AFM phases were observed in Ba$_3$(Co,Mn)Nb$_2$O$_9$ and Ba$_3$CoTa$_2$O$_9$, while only the latter is present in Ba$_3$Ni(Nb,Ta)$_2$O$_9$~\cite{yokota2014,lee2014,hwang2012,ranjith2017,lee2017}.
By applying a magnetic field, Ba$_3$(Ni,Mn)Nb$_2$O$_9$ undergoes multiple magnetic transitions, from 120$^\circ$ AFM phase to a UUD phase and finally to an oblique phase~\cite{hwang2012,lee2014}.
On the contrary, both the UUD and oblique phases are absent in Ba$_3$(Ni,Co)Ta$_2$O$_9$, owing to the higher-order superexchange via Ta-5$d$ orbitals. This is expected to be ferromagnetic, which would compensate for the dominant AFM exchange interaction and reduce 
the total exchange interaction~\cite{lee2017}.

The last member of this family, Ba$_3$MnTa$_2$O$_9$ (BMTO), was synthesized very recently and its magnetic properties have mostly been investigated by magnetization, heat capacity, and electron spin resonance~\cite{mondal2025,patra2026}. Inconsistent conclusions have been drawn regarding its magnetic ground state. Mondal \textit{et al.}\ reported the absence of any long-range magnetic order down to 0.5\,K~\cite{mondal2025}, whereas Patra \textit{et al.}\ claimed that BMTO undergoes an AFM transition at $T_\mathrm{N}\approx 2.6$\,K~\cite{patra2026}.
In this article, we report the systematic study of the magnetic properties of BMTO by combining neutron scattering and muon-spin spectroscopy ({\textmu}SR) techniques, aiming at investigating its magnetic ground state. BMTO undergoes an AFM transition at $T_\mathrm{N}$ $\approx$ 3\,K, below which the manganese moments form a 120$^{\circ}$ AFM order within the $ab$-plane.
The zero-field {\textmu}SR spectra reveal persistent spin fluctuations in the AFM state, which are significantly larger than those of most frustrated magnets with different magnetic lattices. The neutron powder diffraction suggests a sizable anti-site mixing between Mn and Ta atoms in BMTO and the coexistence of long- and short-range magnetic orders, which might account for the enhanced spin fluctuations and the absence of coherent oscillation in the {\textmu}SR spectra. Such an anti-site mixing is sensitive to the synthesis condition, which may account for the different magnetic ground states reported in the previous work.

\begin{figure*}[t]
	\centering
	\includegraphics[width=0.99\textwidth,angle=0]{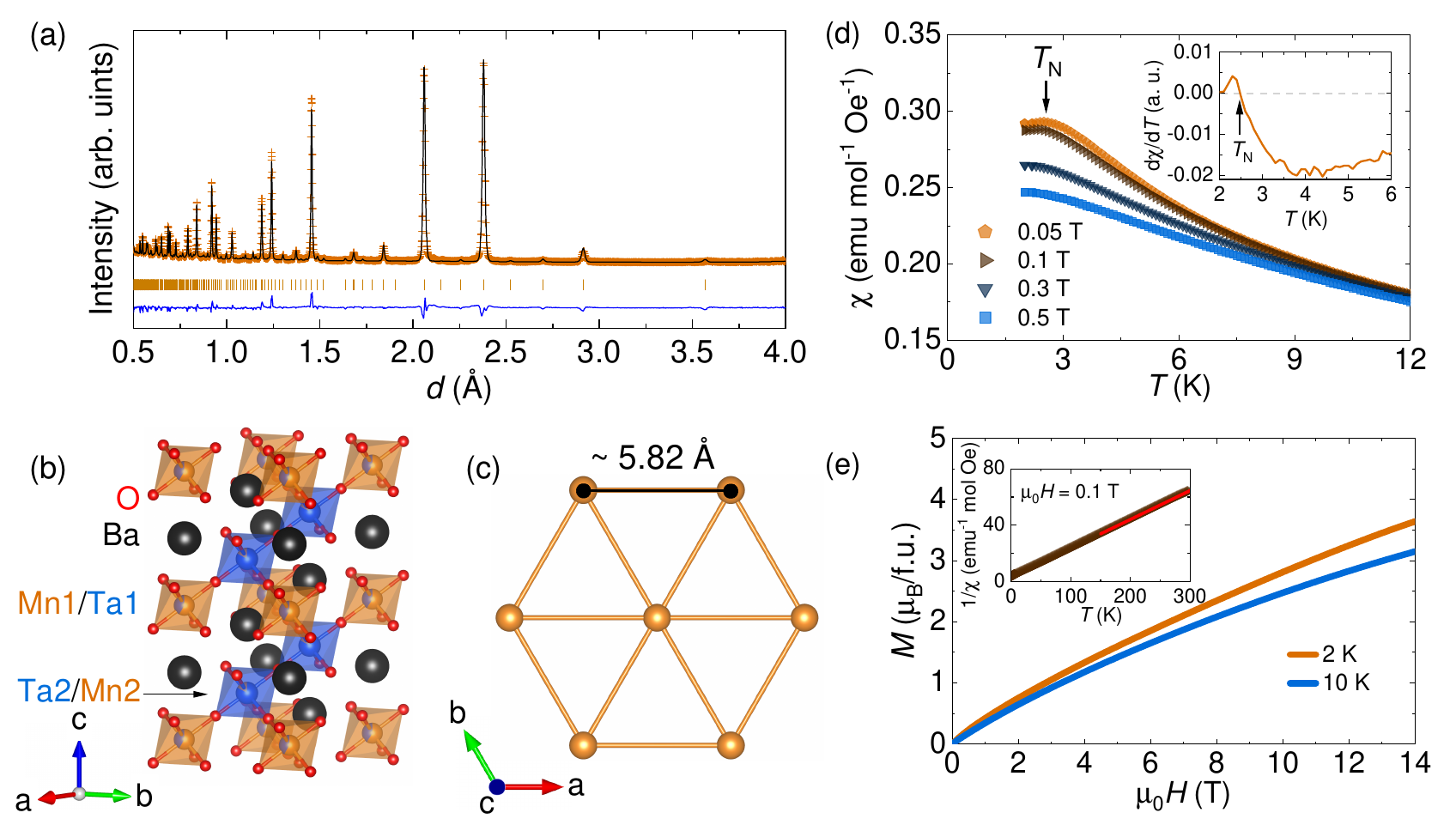}
	\vspace{-2ex}%
	\caption{\label{fig1} (a) Rietveld refinements of the 300-K NPD pattern of BMTO using the space group $P\bar{3}m1$ (No.~164). The resulting goodness of fit parameters are $R_\mathrm{p}$ = 6.19, $R_\mathrm{wp}$ = 7.44, and $R_\mathrm{exp}$ = 1.47. Brown symbols are the experimental data; the black line is the refined profile. The blue line at the bottom shows the residuals, i.e., the difference between the calculated and experimental data. Brown ticks under the pattern indicate the Bragg positions of nuclear reflections. The refined lattice parameters and atomic coordinates are summarized in Table~\ref{tab:atomic}.
		(b) Crystal structure of BMTO. (c) The triangular sublattice of Mn$^{2+}$ viewed along the $c$-axis. (d) Temperature-dependent magnetic susceptibility $\chi(T)$ of BMTO measured under various magnetic fields up to 0.5\,T. The derivative of 0.05\,T-susceptibility with respect to temperature d$\chi$/d$T$ is shown in the inset. (e) Field-dependent magnetization $M(H)$ collected in the AFM (2\,K) and the PM (10\,K) states of BMTO. The inset plots the temperature-dependent inverse susceptibility 1/$\chi(T)$ collected in a field of 0.1\,T up to 300\,K. The red line through the data represents a fit to the Curie-Weiss law.
	}
\end{figure*}

\section{Experimental details\label{sec:details}}\enlargethispage{8pt}
A polycrystalline sample of BMTO was synthesized by the solid-state reaction method. Stoichiometric amounts of BaCO$_3$ (99.99\%), MnCO$_3$ (99.99\%), and Ta$_2$O$_5$ (99.99\%) were mixed and ground thoroughly for 2~h. The mixture was placed into an alumina crucible and sintered at 1100$^\circ$C for 24~h. After grinding the samples again, the powders were pressed into pellets and sintered at 1250$^\circ$C for an additional 24~h. Heat-capacity and magnetization measurements were performed on a Quantum Design physical property measurement system and magnetic property measurement system, respectively.

Neutron powder diffraction was conducted on the General Purpose Powder Diffractometer (GPPD) at the Chinese Spallation Neutron Source (CSNS). Powder samples were loaded into a vanadium can, which was filled with high-purity helium gas and then sealed by indium wire.
The neutron powder diffraction patterns were collected in time-of-flight mode, with wavelengths ranging from 0.1 to 4.8\,$\text{\AA}$. NPD patterns were analyzed using the Rietveld method, as implemented in the \texttt{FULLPROF} suite package~\cite{Rodriguez1993}.

The bulk {\textmu}SR measurements were carried out at the Versatile Muon Spectrometer (VMS) on the $\pi$E1 beamline of the Swiss muon source (S{\textmu}S) at the Paul Scherrer Institut (PSI) in Villigen, Switzerland. For the ZF-{\textmu}SR measurements, to exclude the possibility of stray magnetic fields, all the magnets were preliminarily degaussed, and an active field-compensating facility was used. For the LF-{\textmu}SR measurements, the applied magnetic field was parallel to the muon-spin direction.  The {\textmu}SR spectra were collected upon heating the sample and then analyzed by the \texttt{MUSRFIT} software package~\cite{Suter2012}. All the measurements presented in this work were performed on the same batch of polycrystalline samples.

\section{\label{sec:results}Results and discussion}\enlargethispage{8pt}
\subsection{Crystal structure and magnetic characterization}
To determine the crystal structure of BMTO, neutron powder diffraction experiments were measured at room temperature.
According to the Rietveld refinements of the Neutron powder diffraction (NPD) pattern in Fig.~\ref{fig1}(a), BMTO crystallizes in a hexagonal structure with a space group $P\bar{3}m1$ (No.~164). The refined lattice parameters are $a = b = $ 5.8175(1) $\text{\AA}$ and $c$ = 7.1264(2) $\text{\AA}$. The
optimal atomic coordinates are listed in Table~\ref{tab:atomic}.
Refinements assuming a complete chemical order of Mn and Ta atoms yield a very poor agreement with the NPD pattern (see Fig.~S3~\cite{Supple}).
By contrast, the introduction of anti-site mixing between Mn and Ta atoms closely reproduces the NPD pattern, as evidenced by the significantly reduced goodness of fit. Approximately 40\% of the Mn1 sites are occupied by Ta atoms (Ta1), while about 15\% of the Ta2 sites are occupied by Mn atoms (Mn2) (see details in Table~\ref{tab:atomic}). Given that the Ta2 site is twice as numerous as the Mn1 site, the overall ratio of Ta to Mn atoms remains close to the nominal ratio of 2:1.
Such an anti-site mixing might also be present in other members of the $A_3BC_2$O$_9$ family of materials, to be confirmed by further investigations. As shown in Fig.~\ref{fig1}(b), the crystal structure of BMTO consists of corner-sharing MnO$_6$ (yellow) and TaO$_6$ (blue) octahedra.
Mn atoms form a triangular sublattice [see Fig.~\ref{fig1}(c)], and the TaO$_6$ octahedra and Ba atoms are intercalated between the Mn1 sublattices.

Figure~\ref{fig1}(d) shows the temperature-dependent magnetic susceptibility $\chi(T)$ of BMTO measured at different magnetic fields. For {\textmu}$_0$$H$ = 0.05\,T, as indicated by an arrow, $\chi(T)$ exhibits a distinct magnetic transition at $T_\mathrm{N}$ = 2.5\,K. Both the absence of spontaneous magnetization and the almost linear field-dependent magnetization $M(H)$ [Fig.~\ref{fig1}(e)] confirm an antiferromagnetic (AFM) transition at $T_\mathrm{N}$ in BMTO, consistent with NPD at base temperature (see below).
Although the AFM transition becomes less pronounced in the $\chi(T)$ as the magnetic field increases, it is rather robust against the external field. This is further supported by the heat-capacity measurements shown in Fig.~\ref{fig2}.
As can be seen in the inset of Fig.~\ref{fig1}(e), the high-temperature magnetic susceptibility of BMTO exhibits a clear Curie-Weiss behavior. The estimated effective magnetic moment and the paramagnetic (PM) Curie temperature are {\textmu}$_\mathrm{eff} = 6.2(1)$\,{\textmu}$_\mathrm{B}$ and $\theta_\mathrm{P} = -15.9(1)$\,K, respectively. The effective moment is comparable to the theoretical value of the $S = 5/2$ Mn$^{2+}$ ions (5.91\,{\textmu}$_\mathrm{B}$).
Previous studies have found comparable negative Curie temperatures ($\theta_\mathrm{P}$  = $-12$ K and $-16.1$\,K)~\cite{mondal2025,patra2026}, suggesting the dominance of AFM interactions in BMTO compounds, despite their different synthesis conditions.
The magnetic-susceptibility data were also analyzed using a generalized Husimi ansatz method~\cite{pohle2023}, which yields $\theta_\mathrm{P} = -13.5(2)$\,K and {\textmu}$_\mathrm{eff} = 6.2(1)$\,{\textmu}$_\mathrm{B}$ (see Fig.~S4~\cite{Supple}), both of which are almost identical to the values extracted from the Curie-Weiss fit. For a triangular-lattice Heisenberg antiferromagnet, the nearest-neighbor exchange coupling $J$ can be estimated according to $|\theta_\mathrm{P}| = zJS(S+1)/3k_\mathrm{B}$, where $z = 6$ and $S$ = 5/2 are the coordination number of the triangular lattice and the spin of Mn$^{2+}$, respectively. For BMTO, the estimated nearest-neighbor exchange coupling is $J/k_\mathrm{B}$ $\approx$ 0.8--0.9\,K.

\begin{table}[H]
	\centering
	\caption{\label{tab:atomic} Summary of NPD Rietveld refinements. Lattice parameters, atomic coordinates, and site occupations of BMTO obtained from the room-temperature NPD Rietveld refinements shown in Fig.~\ref{fig1}(a).}
\begin{tabular}{lccccc}
	\hline
	\textrm{Atom}&
	\textrm{Wyckoff}&
	\textrm{$x$}&
	\textrm{$y$}&
	\textrm{$z$} &
	\textrm{Occupation}\\
	\hline
	Ba1        & $1a$ & 0          & 0          & 0          & 1 \\
	Ba2        & $2d$ & 0.333     & 0.667     & 0.675(2)  & 1\\
	Mn1        & $1b$ & 0          & 0          & 0.5        & 0.58(1) \\
	Ta1        & $1b$ & 0          & 0          & 0.5        & 0.42(1) \\
	Ta2        & $2d$ & 0.333     & 0.667     & 0.165(2)  & 0.83(1) \\
	Mn2        & $2d$ & 0.333     & 0.667     & 0.165(2)  & 0.17(1) \\
	O1         & $3e$ & 0.5        & 0          & 0          & 1\\
	O2         & $6i$ & 0.175(1)  & 0.351(1)  & 0.328(1)  & 1 \\  \hline
\end{tabular}
\end{table}
\subsection{Heat capacity}
\begin{figure}[!htb]
	\centering
	\includegraphics[width=0.45\textwidth,angle=0]{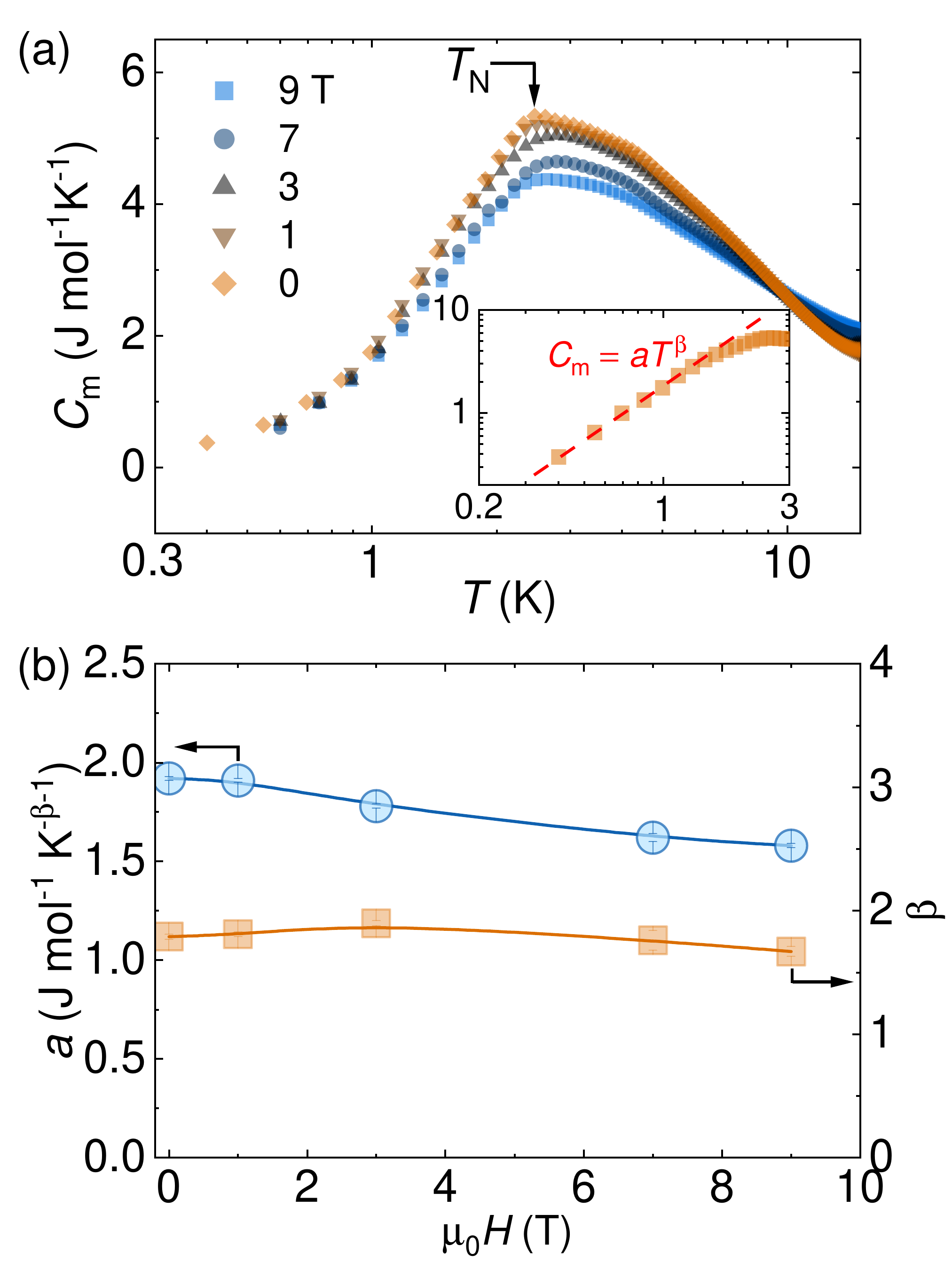}
	\vspace{-2ex}%
	\caption{\label{fig2} (a) Temperature dependence of the magnetic contribution to the heat capacity $C_\mathrm{m}(T)$ of BMTO under various magnetic fields up to 9\,T. The $C_\mathrm{m}$ was obtained by subtracting phonon contribution estimated using a combined Debye–Einstein model (see details in Fig.~S5~\cite{Supple}).
	The inset enlarges the zero-field $C_\mathrm{m}(T)$ at $T \le$ 3\,K, where the red dashed line represents a power-law fit, i.e., $C_\mathrm{m}(T) = aT^{\beta}$.
	(b) Field dependence of the coefficient $a$ and exponent $\beta$ for BMTO, as determined from the power-law fits shown in the inset of panel (a).}
\end{figure}

Heat-capacity measurements of BMTO were performed under various magnetic fields up to 9\,T. After subtracting the phonon contribution (see Fig.~S5~\cite{Supple}), the magnetic contribution to the heat capacity $C_\mathrm{m}(T)$ is presented in Fig.~\ref{fig2}(a) as a function of temperature.
Similar to previous studies~\cite{mondal2025}, using Ba$_3$ZnTa$_2$O$_9$  as a phonon reference, results in a magnetic entropy $S_\mathrm{m}$ of $\sim$81\%  of 
 the theoretical value of $R$ln(2$S$+1) (where $S$ = 5/2 for Mn$^{2+}$ ions). However,  Patra \textit{et al.} found that when using Ba$_3$MgTa$_2$O$_9$ as a phonon reference, $S_\mathrm{m}$ reaches $\sim$90\% of $R$ln6 at temperatures close to 30\,K~\cite{patra2026}.  Such differences in magnetic entropy are most likely due to  incomplete subtraction of the phonon contribution. As shown in Fig.~S5~\cite{Supple}, by using a combined Debye–Einstein model, which reproduces more accurately the phonon contribution, the magnetic entropy corresponds to $\sim$95\% of the theoretical value.
Obviously, the peak-like feature at $T_\mathrm{N}$ = 2.5\,K in the $C_\mathrm{m}(T)$ is attributed to the AFM transition observed in the $\chi(T)$ data [see Fig.~\ref{fig1}(d)]. Although the peak in the  $C_\mathrm{m}(T)$ becomes broader as the magnetic field increases, the transition temperature is almost field independent, consistent with an AFM ground state with a strong magnetic exchange coupling. However, as the magnetic field increases, the entropy moves to higher temperatures, resulting in a crossing of $C_\mathrm{m}$ at $T \approx 10$\,K. The $C_\mathrm{m}(T)$ also shows a weak anomaly at a temperature around 5--6\,K. This anomaly is most likely due to the formation of a short-range magnetic order (see the neutron scattering and {\textmu}SR results below).

Since the low-$T$ heat capacity can provide valuable insights into the low-energy magnetic excitations~\cite{lee2007,zhou_2_2011,ran2007,hermele2008,ding2019,kundu2020,nakatsuji2005,helton2007,okamoto2007,nath2014}, the $C_\mathrm{m}$ data under different magnetic fields were fitted to $C_\mathrm{m}(T)$ = $aT^\beta$ [see dashed line in the inset of Fig.~\ref{fig2}(a)]. The obtained values of the $a$ coefficient and $\beta$ power exponent as a function of the applied field are summarized in Fig.~\ref{fig2}(b). While the $a$ coefficient decreases slightly with the magnetic field, the $\beta$ exponent is almost field independent, again indicating a robust AFM order against external fields in BMTO. For antiferromagnets with a 3D spin-wave dispersion, the $\beta$ exponent is typically close to 3~\cite{nath2014}.
In the $A_3BC_2$O$_9$ family, Sr$_3$Co(Nb,Ta)$_2$O$_9$ exhibits $\beta \approx 3$, resembling the 3D antiferromagnets~\cite{lal2023}. By contrast, $\beta \approx 1.58$ and  $\approx 1$ have been reported in Sr$_3$CuNb$_2$O$_9$ and Sr$_3$CuTa$_2$O$_9$, respectively~\cite{hossain2024,bhattacharya2024}.
In BMTO, $\beta$ is close to 2 and almost independent of the external field, which is remarkably different from Sr$_3$Co(Nb,Ta)$_2$O$_9$ compounds.
The reduced $\beta$ exponent in BMTO may suggest the presence of either low-dimensional magnetism or significant magnetic frustration.
Indeed, a quadratic temperature dependence of the heat capacity has also been observed in magnetically ordered systems with strong frustration. This is attributed to an anomalous low-energy density of states, unconventional magnon excitations, or a soft-mode structure arising from frustration~\cite{delmaestro2007,yaouanc2005}.

\subsection{Neutron diffraction and magnetic structure}

\begin{figure*}[!htp]
\centering
\includegraphics[width=0.94\textwidth,angle=0]{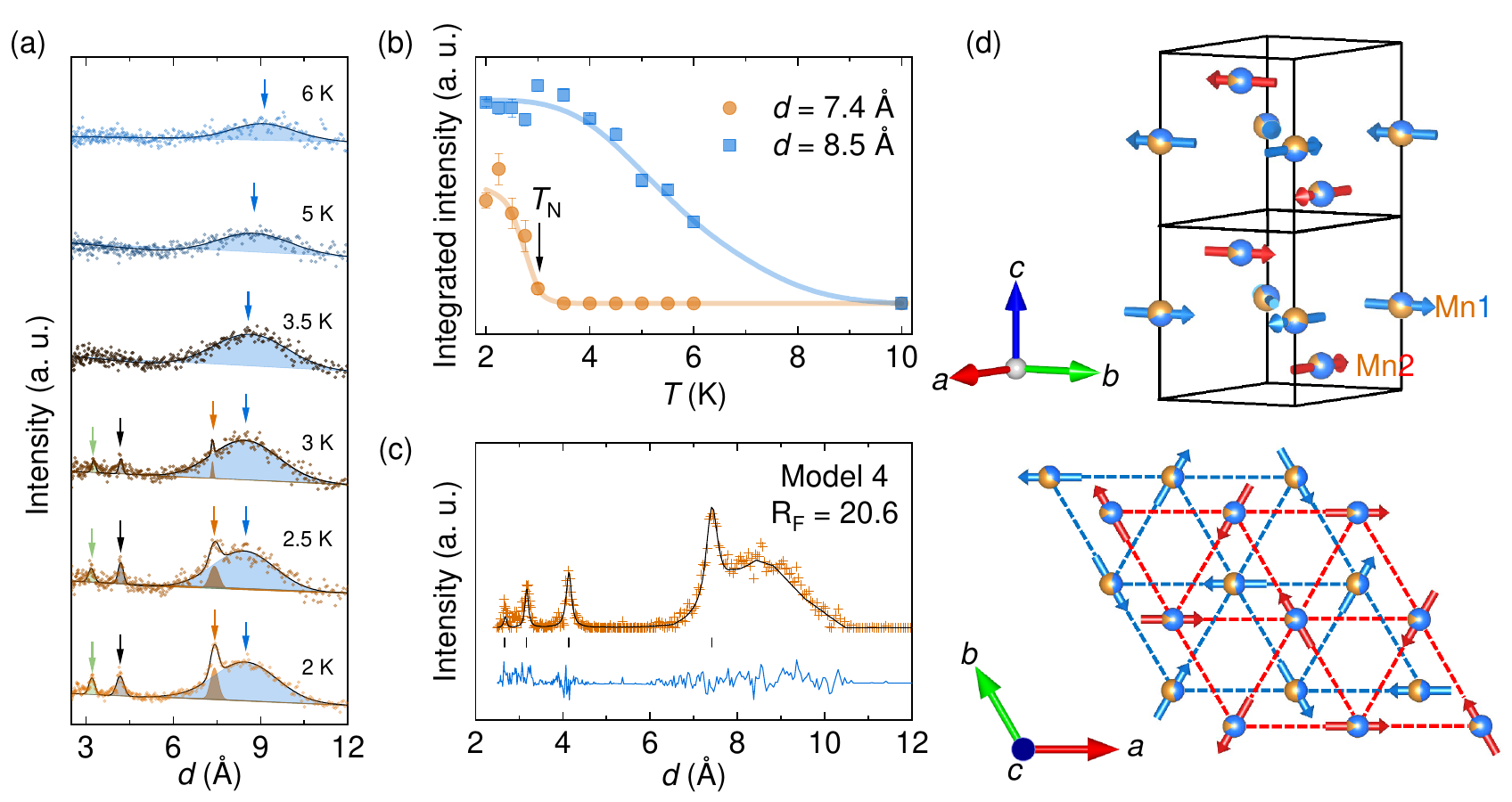}
\caption{\label{fig3} (a) Temperature evolution of the NPD patterns after subtracting the nuclear contribution. Solid lines through the data are fits using multiple Gaussian distribution functions. Green, black, and orange arrows mark the magnetic reflections at $d$ $\approx$ 3.2, 4.1, and 7.4\,\AA, which can be indexed as $(4/3,\,1/3,\,1/2)$ and $(-2/3,\,-2/3,\,3/2)$, $(2/3,\,2/3,\,1/2)$ and $(1/3,\,1/3,\,3/2)$,  and $(1/3,\,1/3,\,1/2)$, respectively,  while the blue arrows indicate the signal attributed to the diffuse scattering at $d$ $\approx$ 8.5\,{\AA}. (b) The integrated intensity as a function of temperature for the magnetic reflection at $d \approx 7.4$\,{\AA} and the broad maximum at $d \sim 8.5$\,{\AA} in panel (a). The results of the magnetic reflections at $d$ $\approx$ 3.2 and 4.1~{\AA} are summarized in Fig.~S6~\cite{Supple}. (c) Rietveld refinement of the NPD pattern collected in the AFM state (i.e., $T$ = 2\,K) by using model 4 (see details in the text). Yellow symbols show the experimental data after subtracting the nuclear contribution (i.e., the 10-K NPD pattern), while the black line is the refined profile. Blue lines at the bottom show the residuals, i.e., the difference between the calculated and the experimental data. The black ticks under the pattern indicate the positions of magnetic reflections. The resulting goodness of fit is $R_\mathrm{F}$ = 20.6. In the Rietveld refinements, the magnetic diffuse scattering was treated as a fixed interpolated background.
(d) The refined magnetic structure of BMTO. At both sites, the Mn$^{2+}$ moments form a 120$^\circ$ magnetic order within the $ab$-plane and are antiferromagnetically aligned along the $c$-axis.}
\end{figure*}

To clarify the magnetic structure of BMTO, neutron powder diffraction data were collected at various temperatures, covering both the AFM and PM states. The magnetic contribution to the NPD patterns was obtained by subtracting the nuclear contribution (here, the 10-K pattern) from the raw data. As shown in Fig.~\ref{fig3}(a), at temperatures below $T_\mathrm{N}$, three distinct magnetic reflections can be clearly identified at $d$ $\approx$ 3.2, 4.1, and 7.4~\AA, respectively, which can be indexed with a magnetic propagation vector $\boldsymbol{k} = (1/3, 1/3, 1/2)$.
The appearance of additional reflections at $T < T_\mathrm{N}$ unambiguously suggests an AFM ground state in BMTO. In addition to these sharp peaks, a broad maximum centered around $d \approx 8.5$~{\AA} is observed. This might be due to the diffuse scattering and is a typical feature of the short-range order or of correlations commonly seen in highly frustrated magnets~\cite{zhu2024,zivkovic2021}.
The temperature evolution of the integrated intensities of both the magnetic reflections and the diffuse-scattering maxima are summarized in Fig.~\ref{fig3}(b) and Fig.~S6 in Supplementary Materials~\cite{Supple}. For the magnetic reflection at $d$ $\approx$ 7.4~\AA, the integrated intensity starts to increase below $T_\mathrm{N}$ $\approx$ 3\,K, consistent with the transition temperature determined from the susceptibility [Fig.~\ref{fig1}(d)] and heat capacity [Fig.~\ref{fig2}(a)]. The other magnetic reflections show a similar
temperature dependence. Conversely, diffuse scattering is present at temperatures well above $T_\mathrm{N}$ and persists even in the AFM state. This indicates that short-range and long-range orders coexist in BMTO, which is fully consistent with the enhanced spin fluctuations we observe below 8\,K (see {\textmu}SR results below). To gain further insight into the short-range correlations, the diffuse scattering was analyzed by reverse Monte Carlo analysis, which reproduces the broad maximum near $d$ $\approx$ 8.5\,{\AA} very well (Fig.~S7~\cite{Supple}). For BMTO, the resulting spin correlations are AFM  for the nearest-neighbor Mn1--Mn1 pairs.

\begin{table}[H]
	\centering
	\caption{\label{tab:basis} Irreducible representations and the relevant basis vectors for both Mn1 and Mn2 sites for Model 4. BASR and BASI represent the real and imaginary parts of the basis vectors. The IRs for other models are listed in Table~S2~\cite{Supple}.}
\vspace{4pt}
\begin{tabular}{lcccc}
	\hline
Site/position &	IR  &Basis vectors &  BASR         &  BASI  \\ \hline
Mn1(1$b$)	& $\tau$3 &  $\psi\,1$ & (1, 0, 0) & (-1/$\sqrt{3}$, -2/$\sqrt{3}$, 0) \\
Mn1(1$b$)	& $\tau$3 & $\psi\,2$ & (0, -1, 0) & (2/$\sqrt{3}$, 1/$\sqrt{3}$, 0) \\ \hline
Mn2$a$(2$d$) &	$\tau$1 &$\psi\,3$  & (1, 1, 0)   &(-1/$\sqrt{3}$, 1/$\sqrt{3}$, 0)  \\
Mn2$b$(2$d$) &	$\tau$1 &$\psi\,3$  & (1, 1, 0)   &(1/$\sqrt{3}$, -1/$\sqrt{3}$, 0)  \\
	\hline
\end{tabular}
\end{table}

\begin{figure*}[!tp]
	\centering
	\includegraphics[width=0.8\textwidth,angle=0]{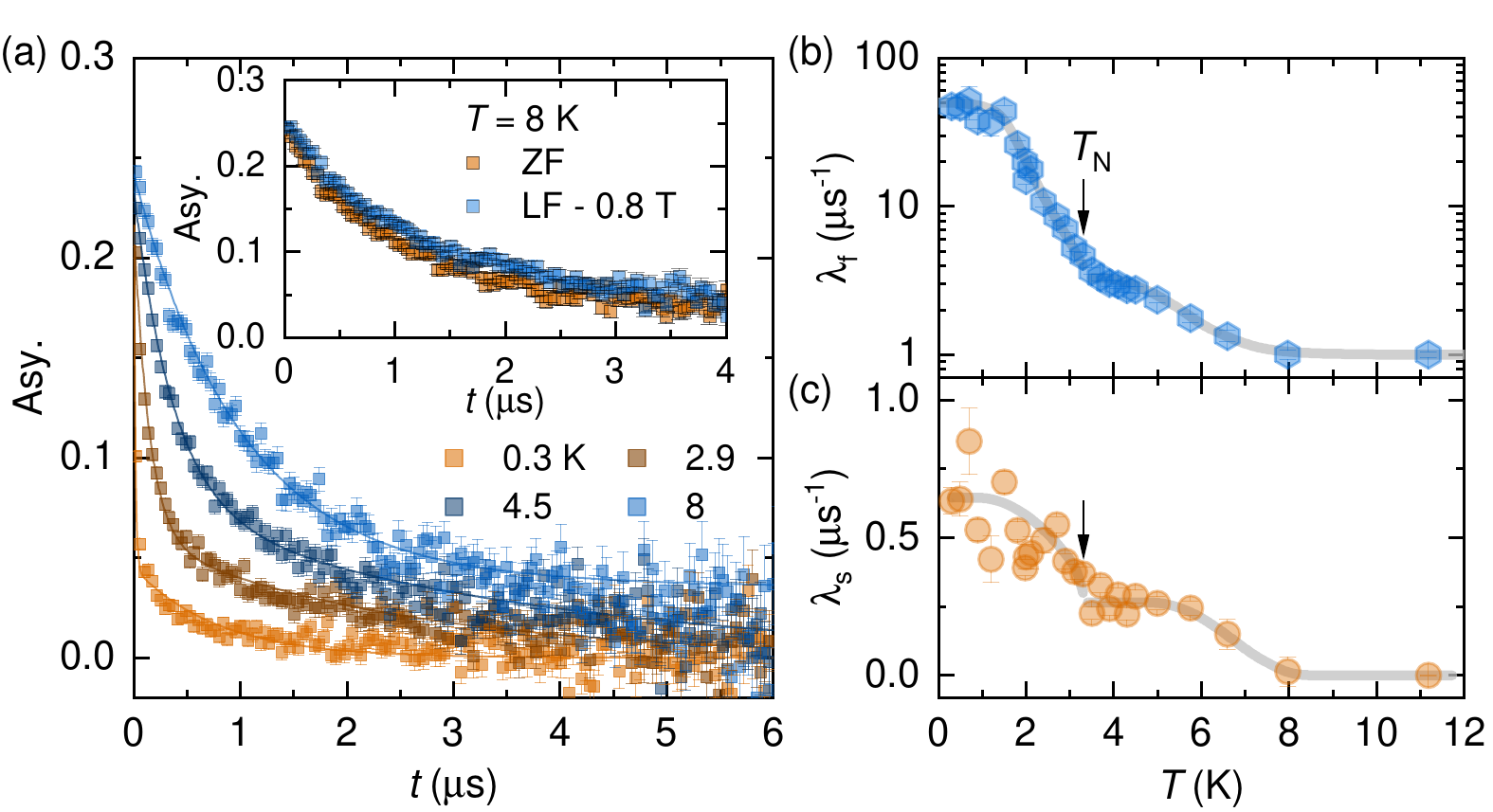}
	\caption{ \label{fig4} (a) Representative ZF-{\textmu}SR spectra collected in a longitudinal muon-spin configuration (i.e., $p_\mathrm{\mu} \parallel S_\mathrm{\mu}$) at different temperatures, covering both the PM and AFM states of BMTO. Solid lines through the data are fits to Eq.~\eqref{eq:zf} described in the text. The inset shows the LF-{\textmu}SR spectra collected at 8\,K in a field of $\mu_0$$H$ = 0 and 0.8\,T, with the applied field being parallel to the muon-spin direction. Temperature evolution of the extracted fast- $\lambda_\mathrm{f}(T)$ (b) and slow $\lambda_\mathrm{s}(T)$ (c) muon-spin relaxation rates for BMTO. Solid lines are guides to the eyes, while the arrows mark the AFM transition at $T_\mathrm{N}$.
	}
\end{figure*}

The magnetic structure of BMTO was determined from the Rietveld refinements of the NPD pattern collected at base temperature [see Fig.~\ref{fig3}(c)].
Due to the presence of Ta/Mn anti-site mixing (see Table~\ref{tab:atomic}), we had to apply five different models to reproduce the NPD profile. Model 1 assumes that the Mn$^{2+}$ moments on site 1 (1$b$) are collinearly aligned along the $c$-axis with an up-up-down configuration, while the magnitude of the magnetic moments is modulated. For model 2,  Mn$^{2+}$ moments on site 1 (1$b$) are 120$^{\circ}$ AFM ordered, while there are no moments on site 2 (2$d$), and vice versa for model 3. For model 4, we assume that Mn$^{2+}$ ions on both the inequivalent sites are 120$^{\circ}$ AFM ordered and have the same magnetic moments. For model 5, the Mn$^{2+}$ moments on the two inequivalent sites are refined independently, and have different magnitudes. The Rietveld refinements of models 1, 2, 3 and 5 are summarized in Fig.~S8~\cite{Supple}, while the results of model 4 are presented in Fig.~\ref{fig3}(c).

Among the above models, model 4 shows the best agreement with the NPD pattern, reflected by the smallest $R_\mathrm{F}$ = 20.6.
The refined magnetic structure has a magnetic space group $Ccm$ (BNS 8.35). The irreducible representations (IRs) used in model 4 are summarized in Table~\ref{tab:basis}. 
For $\tau_3$ at the Mn1 site, the two basis vectors ($\psi_1$ and $\psi_2$) describe a coplanar $120^\circ$ AFM structure with opposite vector chiralities. For $\tau_1$ at the Mn2 site, the basis vector $\psi_3$ describes coplanar $120^\circ$ AFM order with opposite vector chiralities at the two symmetry-related positions, Mn2$a$ and Mn2$b$. The refined magnetic structure of BMTO is shown in Fig.~\ref{fig3}(d). The magnetic moments of Mn$^{2+}$ ions form a 120$^{\circ}$ AFM order within the $ab$-plane and are antiferromagnetically aligned along the $c$-axis. Such a 120$^{\circ}$ order leads to significant magnetic frustration and, thus, to magnetic fluctuations in BMTO. The refined Mn$^{2+}$ moment is about 0.715 {\textmu}$_\mathrm{B}$ per Mn site. After taking into account the anti-site Ta/Mn mixing, the ordered moment remains far below the theoretical value of  5~{\textmu}$_\mathrm{B}$ for Mn$^{2+}$ with $S$ = 5/2. In frustrated systems, spin fluctuations can significantly reduce the ordered moment. This reduction is often observed in various frustrated magnets~\cite{ranjith2015,raymond2024,paddison2021,gaudet2026}. In addition, the presence of short-range order may also lead to a reduction in the ordered moment~\cite{hayes2011,sahinbay2024}. In BMTO, the significantly reduced ordered magnetic moment is most likely due to the combined effect of strong magnetic frustration and the coexistence of long- and short-range magnetic orders.

\subsection{Muon-spin spectroscopy and spin fluctuations}

The large gyromagnetic ratio of muons, combined with their availability as 100\% spin-polarized beams, makes muon-spin spectroscopy one of the most sensitive magnetic probes~\cite{Yaouanc2011,Amato2024,Blundell2021}. Here, to further investigate the magnetic properties of BMTO, a series of zero-field (ZF-) {\textmu}SR spectra were collected at different temperatures, covering both the PM and AFM states. As shown in Fig.~\ref{fig4}(a), a coherent oscillation, a typical characteristic of magnetic materials with a long-range order~\cite{Yaouanc2011,Amato2024,Blundell2021}, is absent in the ZF-{\textmu}SR of BMTO. In general, there are a few possibilities for the absence of coherent oscillation in the ZF-{\textmu}SR spectra of magnetically ordered materials. \textit{First}, the internal field at the muon-stopping sites might be very large, i.e., beyond the measurement limit of the ZF-{\textmu}SR technique. For Mn$^{2+}$ ions, the $S = 5/2$ implies an effective moment of 5.91~{\textmu}$_\mathrm{B}$, which is much smaller than the effective moment of Eu$^{2+}$ ions (7.94~{\textmu}$_\mathrm{B}$). However, ZF-{\textmu}SR successfully reveals internal fields of 0.9\,T and 1.35\,T in the ordered state of EuGa$_4$ and EuFe$_2$P$_2$, respectively~\cite{Zhu2022,Guguchia2013}. In addition, a rapid decrease in the ZF-{\textmu}SR asymmetry is generally expected for a large internal field. Therefore, the absence of coherent oscillations in BMTO is very unlikely due to the field amplitude being too high. \textit{Second}, strong spin fluctuations in the magnetically ordered state might result in an averaged zero local field. For example, the absence of coherent oscillations has previously been observed in the EuCd$_2$As$_2$ antiferromagnet~\cite{Ma2019}, where strong spin fluctuations lead to a Weyl semimetal state in the PM phase and are significantly enhanced in the AFM phase. Resonant elastic X-ray scattering measurements suggest an $A$-type AFM structure with in-plane magnetic moments in EuCd$_2$As$_2$~\cite{Rahn2018}. Furthermore, the sizable Ta/Mn anti-site mixing we observe in BMTO, and the local disorder at the Mn atoms may also suppress the coherent oscillations~\cite{kojima2004,adam2025}.

Considering the suppression of coherent oscillations by strong spin fluctuations in BMTO, its ZF-{\textmu}SR spectra were analyzed using the following equation:
\begin{equation}
	\centering
	\label{eq:zf}
	A_\mathrm{ZF}(t) = A_\mathrm{f}e^{-\lambda_\mathrm{f} t} + A_\mathrm{s}e^{-\lambda_\mathrm{s} t}.
\end{equation}
Here, $\lambda_\mathrm{f}$ and $\lambda_\mathrm{s}$ represent the fast and slow muon-spin relaxation rates, while $A_\mathrm{f}$ and $A_\mathrm{s}$ correspond to their initial asymmetries. The derived muon-spin relaxation rates as a function of temperature are summarized in Figs.~\ref{fig4}(b) and \ref{fig4}(c), while their asymmetries are presented in Fig.~S9 of the Supplementary Materials\cite{Supple}. Both $A_\mathrm{f}$ and $A_\mathrm{s}$ exhibit a weak temperature dependence.
In a typical polycrystalline magnetic material with non-preferential orientation, the fast and slow relaxation channels are related to muons whose initial spin is statistically pointing 2/3
of the cases perpendicular to the local magnetic field and 1/3 of the cases along it~\cite{Yaouanc2011,Amato2024,Blundell2021}. Clearly, this is not the case for BMTO, where
$A_\mathrm{f}$ is about three times larger than $A_\mathrm{s}$ in the AFM state. This indicates that the fast muon-spin relaxation channel dominates the ZF-{\textmu}SR spectra (see Fig.~S9~\cite{Supple}).
For typical materials with a long-range magnetic order, spin fluctuations are the strongest close to the onset of such an order, resulting in diverging muon-spin relaxation rates at the magnetic ordering temperature~\cite{Yaouanc2011,Amato2024,Blundell2021,Zhu2022,Guguchia2013}. In BMTO, both $\lambda_\mathrm{f}$ and $\lambda_\mathrm{s}$ start to increase below $T \approx$ 8\,K and exhibit a sharp upturn at $T_\mathrm{N}$ $\approx$ 3\,K. The increased muon-spin relaxation rates below 8\,K are highly consistent with the appearance of diffuse scattering in the NPD pattern in Fig.~\ref{fig3}(a), signaling the onset of a short-range magnetic order in BMTO.
The sudden increase in the relaxation rate at $T_\mathrm{N}$ is also different from what is observed in most magnetic materials~\cite{Yaouanc2011,Amato2024,Blundell2021}.
The $\lambda_\mathrm{f}$ exhibits a plateau at $T \le$ 1.5\,K, a phenomenon frequently observed in strongly frustrated magnets that has become a hallmark of QSL candidate materials~\cite{ding2018,bordelon2019,ding2019,fak2012,lang2016,li2016,choi2012}.
In the QSL candidates, the low-temperature plateau in the muon-spin relaxation rate is primarily attributed to the quantum fluctuations in a highly entangled QSL state. By contrast, a similar plateau in BMTO is caused by persistent spin fluctuations resulting from the combined effects of Ta/Mn anti-site mixing and the coexistence of long- and short-range magnetic orders.
In the studied temperature range, $\lambda_\mathrm{f}$ is always significantly larger than $\lambda_\mathrm{s}$.
In particular, below $T_\mathrm{N}$, $\lambda_\mathrm{f}$ is almost two orders of magnitude larger than $\lambda_\mathrm{s}$ [see Figs.~\ref{fig4}(b) and \ref{fig4}(c)]. In BMTO, $\lambda_\mathrm{f}$ reaches about 48~{\textmu}s$^{-1}$ at base temperature (0.3\,K), which is the largest value among the known frustrated systems (see details in Table~\ref{tab:family}).

\begin{table}[H]
	\centering
	\caption{\label{tab:family} Summary of magnetic frustration ratio $f$ and
		of low-temperature ZF muon-spin relaxation rates for various types of frustrated magnets.}
	\begin{tabular}{lcccc}
		\hline
		\textrm{Compound}&
		\textrm{Magnetic lattice}&
		\textrm{$f$} &
		\textrm{$\lambda$ ({\textmu}s$^{-1}$)}&
		\textrm{Ref.}\\
		\hline
		ZnCu$_3$(OH)$_6$Cl$_2$        & Kagome      & $\infty$  &   0.5   &  \cite{helton2007,fak2012} \\
		Tm$_3$Sb$_3$Zn$_2$O$_{14}$    & Kagome      & $\infty$  &   1.3   &  \cite{ding2018} \\
		MgFe$_3$(OH)$_6$Cl$_2$        & Kagome      & 3.9       &   0.08  &  \cite{fujihala2017} \\
		Na$_2$IrO$_3$                 & Honeycomb   & $\infty$  &    10   &  \cite{singh2012,choi2012} \\
		$\alpha$-RuCl$_3$             & Honeycomb   & 2.9       &    3.5  &   \cite{sears2015,lang2016} \\
		H$_3$LiIr$_2$O$_6$            & Honeycomb   & $\infty$  &     4.3 &  \cite{yang2024} \\
		YbMgGaO$_4$                   & Triangular  & $\infty$  &     0.3 &  \cite{li2016} \\
		NaYbO$_2$                     & Triangular  & $\infty$  &    0.9  & \cite{bordelon2019,ding2019} \\
		Ba$_2$La$_2$NiW$_2$O$_{12}$   & Triangular  & 4.1       &    0.53 & \cite{yu2023} \\
		Ba$_3$MnTa$_2$O$_9$           & Triangular  & 5.3       &    48   & This work     \\
		\hline
	\end{tabular}
	\\
\end{table}

Such significant and  persistent spin fluctuations at $T \ll T_\mathrm{N}$ are most likely attributed to the strong magnetic frustration in BMTO. The triangular lattice usually promotes a large magnetic frustration~\cite{paddison2017,li2020,cheng2011,zhou2012,gao2022,sheng2025,bordelon2019,xiang2024,anderson1973,collins1997,shirata2012,starykh2015}, often quantified by the ratio $f$ = $|\theta_\mathrm{P}|$/$T_\mathrm{N}$, with $\theta_\mathrm{P}$ the PM Curie temperature, as estimated from the temperature-dependent magnetic susceptibility [see inset in Fig.~\ref{fig1}(e)]. In BMTO, $f = 5.3$ is larger than that of other frustrated magnets with a long-range order (see Table~\ref{tab:family}).
The robust spin fluctuations in BMTO are further supported by the longitudinal-field (LF-) {\textmu}SR measurements.  As shown in the inset of Fig.~\ref{fig4}(a), the {\textmu}SR spectrum in a 0.8\,T longitudinal field is almost identical to that collected in a zero-field condition, implying that muon spins cannot be decoupled in such a considerable longitudinal field.
Therefore, in BMTO spin fluctuations are relatively robust against
the external field, thus resembling those of other strongly frustrated magnets with exotic quantum states~\cite{ding2018,bordelon2019,ding2019,fak2012,lang2016,li2016,choi2012,lee2021-1}.
In addition, the persistent spin fluctuations may also be related to the combined effects of Ta/Mn anti-site mixing and the coexistence of long- and short-range magnetic orders in BMTO. Indeed, according to the weak-transverse-field {\textmu}SR measurements, the estimated static magnetic volume fraction of BMTO is close to 66\% (see Fig.~S10~\cite{Supple}).

\section{\label{ssec:diss} Discussion}

\begin{figure}[th]
	\centering
	\includegraphics[width=0.42\textwidth,angle=0]{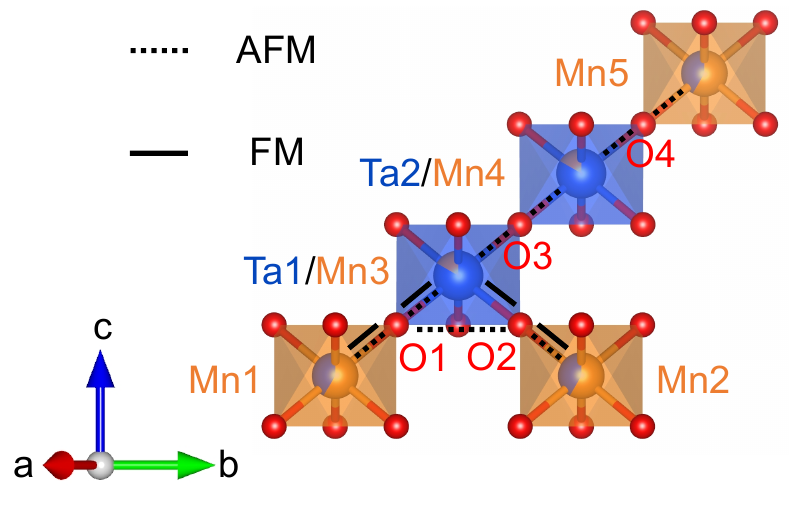}
	\vspace{-2ex}%
	\caption{\label{fig5} The main pathways of superexchange interactions in BMTO.}
\end{figure}

We now discuss the possible exchange interactions in BMTO. The dominant intralayer superexchange pathway is Mn1--O1--O2--Mn2, while the dominant interlayer pathway is Mn1--O1--Ta1--O3--Ta2--O4--Mn5, as illustrated in Fig.~\ref{fig5}. In addition, the Mn1--O1--Ta1--O2--Mn2 pathway also contributes to the overall exchange interactions.
According to the Goodenough--Kanamori rules~\cite{kanamori1959}, the former two pathways are AFM, whereas the latter pathway is ferromagnetic (FM) (see details in Fig.~S11~\cite{Supple}). The NPD refinements (see Fig.~\ref{fig3}) suggest that Mn atoms on the 2$d$ sites are also ordered. Therefore, an additional exchange pathway, namely, Mn1--O1--Mn3, should be considered. Such an interaction is a consequence of the Mn/Ta anti-site mixing.
By using the parameters $J/k_\mathrm{B}$ $\approx$ 1.2\,K and $J_\perp/k_\mathrm{B}$ $\approx$ 0.16\,K derived from density functional theory (DFT)~\cite{patra2026}, we performed classical Monte Carlo annealing, which yields a magnetic ground state with a 120$^{\circ}$ in-plane order and antiparallel stacking along  the $c$ axis (Fig.~S12 of~\cite{Supple}). Such a spin configuration is identical to the Model 2 in Fig.~S8~\cite{Supple}. It is noted that the Model 4 in Fig.~\ref{fig3}(d) is similar to the DFT predicted ground state, exhibiting the same Mn1 ordering pattern, but with additional ordered moments on the Mn2 sites.

In diluted magnets, where magnetic ions are substituted by nonmagnetic ions, long-range magnetic order can be suppressed~\cite{fu2023,n2025}. The Mn/Ta anti-site mixing in BMTO is fundamentally different from that in diluted magnets. Despite occupying two different atomic sites (Mn1 and Mn2), the total concentration of Mn$^{2+}$ ions remains unchanged.
Although the $\sim60\%$ Mn occupancy of the Mn1 sublattice alone would correspond to a highly depleted triangular lattice, it is still above the 50\% site-percolation threshold of the triangular lattice~\cite{sykes1964}. Above this threshold, the occupied sites can form a connected cluster which extends across the whole lattice.
A connected Mn1 magnetic network, therefore, survives despite substantial dilution, allowing exchange correlations to extend across the lattice plane. Interlayer exchange and additional connections through Mn2 sites can further support long-range magnetic order. Locally, vacancies and different exchange environments may distort the ideal $120^\circ$ angles, allowing the coexistence of short-range correlations with the averaged ordered pattern.

In general, the anti-site disorder may influence the magnetic properties in different ways. For example, in YbMgGaO$_4$, the disorder arises from the random mixing of nonmagnetic Mg$^{2+}$ and Ga$^{3+}$ ions on the same atomic site~\cite{parker2018,zhu2017}. Such disorder modifies the local charge environment, thus randomizing the pseudodipolar interactions and destroying the long-range stripe order through spin-orbit coupling. As a consequence, anti-site disorder in YbMgGaO$_4$ leads to short-range disordered spin domains, and magnetic properties resembling a QSL state.
By contrast, the anti-site disorder in Zn$_x$Cu$_{4-x}$(OH)$_6$Cl$_2$ arises from the site mixing between nonmagnetic Zn$^{2+}$ and magnetic Cu$^{2+}$ ions. The substitution of Cu$^{2+}$ by Zn$^{2+}$ can directly modify the magnetic exchange interactions between magnetic ions~\cite{kremer2025,hering2022}.

Similar to the Zn$_x$Cu$_{4-x}$(OH)$_6$Cl$_2$ case, anti-site mixing between magnetic and nonmagnetic ions has been observed in the $A_3BC_2$O$_9$ family, including here BMTO. The anti-site mixing between Cu$^{2+}$ and Nb$^{5+}$ (Ta$^{5+}$) ions even leads to a structural distortion in Sr$_3$CuNb$_2$O$_9$ and Sr$_3$CuTa$_2$O$_9$~\cite{hossain2024,bhattacharya2024}.
Such anti-site mixing can destroy the long-range order and lead to other exotic states, e.g., a QSL-like or a random singlet ground state.
In addition, e.g., in BMTO, anti-site mixing between Mn$^{2+}$ and Ta$^{5+}$ ions introduces an additional interlayer Mn-O-Mn exchange pathway, which directly influences the magnetic interactions. Anti-site mixing also creates local inhomogeneities at the magnetic sites, and leads to the coexistence of long- and short-range magnetic orders, as revealed by ZF-{\textmu}SR spectra in BMTO. Therefore, investigating the local magnetic properties of the $A_3BC_2$O$_9$ family for different degrees of anti-site mixing could be interesting, as the latter is easily controlled via synthesis conditions~\cite{hwang2012}.

This is clearly reflected in the BMTO compound, whose magnetic ground state is highly sensitive to the synthesis conditions, in particular, to the degree of Mn/Ta anti-site mixing. For example, R. Mondal \textit{et al.} and S. P. Patra \textit{et al.}\ reported an Mn1 occupancy of $\sim$85\% and $\sim$77\%, respectively~\cite{mondal2025,patra2026}. In our BMTO sample, the Mn1 occupancy is much lower, 58\%. No long-range magnetic order was observed down to 0.5 K in BMTO with a relatively low degree of anti-site mixing. As the anti-site mixing increases, a long-range AFM order develops at $T <$ 3\,K, which coexists with a short-range order in BMTO with a moderate degree of anti-site mixing, as confirmed by our combined {\textmu}SR and neutron scattering studies. 
Although frustrated magnets do not favor chemical disorder, its presence is unavoidable in the $A_3BC_2$O$_9$ family of materials.  Exploring  the effect of chemical disorder is crucial to understanding the magnetic properties of these materials. In addition, exploring the interplay between chemical disorder, frustration, and magnetism in the $A_3BC_2$O$_9$ family  by controlling the synthesis conditions (e.g., temperature, cooling rate, etc.) could be interesting.

\section{\label{ssec:Sum}Conclusion}
In summary, the magnetic properties of Ba$_3$MnTa$_2$O$_9$ were systematically studied by a variety of techniques.
BMTO undergoes a magnetic transition at $T_\mathrm{N} \approx$ 3 K, below which the manganese moments on both nonequivalent sites form a 120$^\circ$ AFM order within the $ab$-plane, while being antiferromagnetically aligned along the $c$-axis. The zero-field {\textmu}SR reveals the absence of coherent oscillations and the persistence of significant spin fluctuations well inside the AFM state. Both these phenomena are most likely
related to the anti-site mixing between Mn and Ta atoms and the coexistence of long- and short-range orders. Our work suggests the crucial role of anti-site mixing in determining the magnetic properties of the $A_3BC_2$O$_9$ family. Future studies, including the growth of single crystals and the systematic control of anti-site mixing, are highly desirable to further study the magnetic properties of the $A_3BC_2$O$_9$ family and to search for possible exotic magnetic states.\\

This work was supported by the Natural Science Foundation of China (Grant Nos. 12350710785, 12561160109, and 12374105), and the Fundamental Research Funds for the Central Universities. O.O.\ and S.G.\ acknowledge financial support from the National Science Foundation of China (Grant No.\ 12374152), and Y.X. acknowledges financial support from the National Science Foundation of China (Grant Nos.\ 12574117 and 12274125), while J.M.\ was supported via Grant Nos.\ U2032213 and 12334008.
The authors acknowledge allocation of beam time at S{\textmu}S (VMS) and support from the East China Normal University Multifunctional Platform for Innovation (006). The authors also thank the staff members of the General Purpose Powder Diffractometer (31113.02.CSNS.GPPD) at the China Spallation Neutron Source (CSNS), for providing technical support and assistance in data collection and analysis. \\

\bibliography{BMTO}

\end{document}